\documentclass[aps,pra,reprint,amsmath,amssymb,superscriptaddress,floatfix]{revtex4-2}
\usepackage{graphicx,bm,placeins}
\newcommand{\ii}{\mathrm{i}}
\begin{document}
\title{Spatial filtering and stability in broad-area semiconductor lasers: from paraxial to nonparaxial coupling}
\author{Ramon Herrero}
\affiliation{Department of Physics, Universitat Polit\`ecnica de Catalunya, Terrassa, Spain}
\author{Chun-Yu Cho}
\affiliation{National United University, Miaoli, Taiwan}
\author{Muriel Botey}
\affiliation{Department of Physics, Universitat Polit\`ecnica de Catalunya, Terrassa, Spain}
\author{Kestutis Staliunas}
\affiliation{Department of Physics, Universitat Polit\`ecnica de Catalunya, Terrassa, Spain}
\affiliation{Instituci\'o Catalana de Recerca i Estudis Avan\c cats (ICREA), Barcelona, Spain}
\affiliation{Laser Research Center, Vilnius University, Vilnius, Lithuania}
\date{December 21, 2026}

\begin{abstract}
Filamentation limits the brightness of broad-area edge-emitting semiconductor lasers. An active two-dimensional grating couples axial light to oblique waves and provides angular gain discrimination. We derive a transverse phase-stability criterion controlled by the scattering angle and complex coupling. In finite-cavity simulations, an internal angle of only $3^\circ$ nearly eliminates transverse breakup, enhancing useful axial power and on-axis angular power density about fourfold and eightfold relative to an unmodulated laser at the reference excess gain. Larger angles strengthen linear discrimination but yield little further improvement of the already coherent beam. Direct two-envelope calculations at $1.5^\circ$ with weaker coupling corroborate transverse stabilization when intra-envelope interference is retained. Temporal power variations can persist, with spectral spacings consistent with longitudinal cavity resonances. Transverse mode discrimination, beam brightness, and longitudinal stability therefore need to be distinguished.

\end{abstract}
\maketitle

\section{Introduction}

Broad-area semiconductor lasers offer high optical power from a compact device. Increasing the aperture width increases the available power, but not necessarily the brightness: unrelated phases across the aperture make the beam difficult to focus. In a semiconductor medium an intensity fluctuation depletes the carriers, changing the refractive index and focusing light back into the fluctuation. This feedback produces filaments and spatially complex emission \cite{hess95,marc96,marc97,hess96,henry82}. Rather than filtering away unwanted light outside the laser, we seek to regularize the intracavity field so that more of the power contributes to a narrow beam.

Spatial filtering and phase locking have been investigated in resonant antiguided structures, laser arrays and external-feedback configurations \cite{leidner12,wenzel13,mandre05,vaneijk91,agrawal85,botez86,botez89,spreemann10,sobczak14}. Photonic crystals can filter angles inside a material \cite{maigyte10,purlys14,gailevicius19,maigyte15,babayigit23}; modifying diffraction alone is a different mechanism \cite{purlyscoll14}. Complex gain and index coupling can favor a common phase \cite{longhiFeng18,longhi18,longhi22}. Non-Hermitian coupling has also been explored to regularize vertical-cavity laser emission and phase-lock semiconductor laser arrays \cite{ahmed19,medina21}. Here we seek a selective gain for a near-axial intracavity field.
\begin{figure}[t]
\includegraphics[width=\columnwidth]{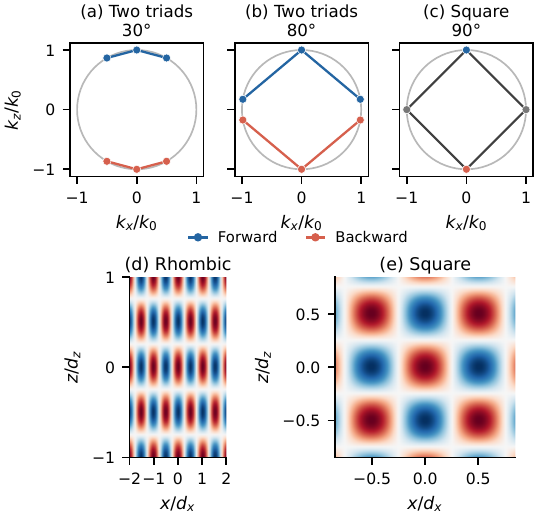}
\caption{Resonance geometries and real-space modulation. (a,b) Two counterpropagating triads at the smaller angle $\theta=30^\circ$ and the large angle $80^\circ$ (forward blue, backward red). (c) Square limit: the oblique waves coincide pairwise in the two transverse directions (gray). (d,e) The corresponding rhombic ($30^\circ$) and square modulation profiles $\cos(q_x x)\cos(q_z z)$ are shown with their physical aspect ratios, in units of their respective lattice periods. Alternating red and blue denote opposite signs of the modulation. At $3^\circ$, $d_z/d_x\simeq38$; the $30^\circ$ profile makes the elongated cells easier to visualize.}
\label{fig:geometry}
\end{figure}

Periodic gain--loss modulation has been proposed as an angular filter \cite{staliunas2009} and demonstrated in semiconductor amplifiers \cite{herrero2012,radziunas13}. Pump and index modulation can be combined \cite{ahmed18,zeghuzi21}. Spatially structured current injection improves beam shaping under suitable conditions, but filamentation and side lobes can persist \cite{facao26}. Gain selection in an unsaturated amplifier is not equivalent to stability in a saturated resonator.

We use the scattering angle to control transverse coupling. Two counterpropagating triplets of waves are coupled by a rhombic grating; in the square limit the oblique waves become transverse (Fig.~\ref{fig:geometry}). This shares a resonance principle with photonic-crystal surface-emitting lasers \cite{yoshida23,noda24}, but the radiation is collected from the end facet of an elongated cavity.

We derive the angular selection and phase-stability criteria, then examine coherent output power and finite-cavity dynamics \cite{ning97,radziunas14}.

\section{Resonance geometry and angular selection}

An active grating redistributes axial light among resonant oblique directions. In the paraxial limit the amplifier field envelope satisfies
\begin{equation}
\partial_z E=\frac{\ii}{2k_0}\partial_x^2 E+
[g_0+4c\cos(q_x x)\cos(q_z z)]E,
\end{equation}
where $k_0=2\pi n/\lambda_0$, $g_0$ is the common field gain, and $c=m_r+\ii m_i$ is the complex grating coupling. The three resonant wave vectors are the axial one and two tilted ones. Removing the common gain and diffraction phase, their envelopes obey
\begin{equation}
\frac{d}{dz}\begin{pmatrix}A_0\\A_+\\A_-\end{pmatrix}
=\begin{pmatrix}0&c&c\\c&\ii(\delta-u)&0\\c&0&\ii(\delta+u)\end{pmatrix}
\begin{pmatrix}A_0\\A_+\\A_-\end{pmatrix},
\end{equation}
with $u=q_xK_x/k_0$, $\delta=q_z-q_x^2/(2k_0)$ and $K_x$ the transverse momentum of the envelope. At resonance ($\delta=0$), the eigenvalues are $0,\pm\sqrt{2c^2-u^2}$. For a purely dissipative coupling ($c=m_r>0$), the maximum growth is
\begin{equation}
 G(K_x)=\sqrt{2}m_r-\frac{(q_x/k_0)^2}{2\sqrt{2}m_r}K_x^2+O(K_x^4).
 \label{eq:paraxial}
\end{equation}
The curvature in Eq.~\eqref{eq:paraxial} selects the near-axial field. The relative power gain in a long unsaturated amplifier is $\exp\{2L[G(K_x)-G(0)]\}$. This explains the filtering mechanism and its weakness when $q_x/k_0$ is small.

\begin{figure}[t]
\includegraphics[width=\columnwidth]{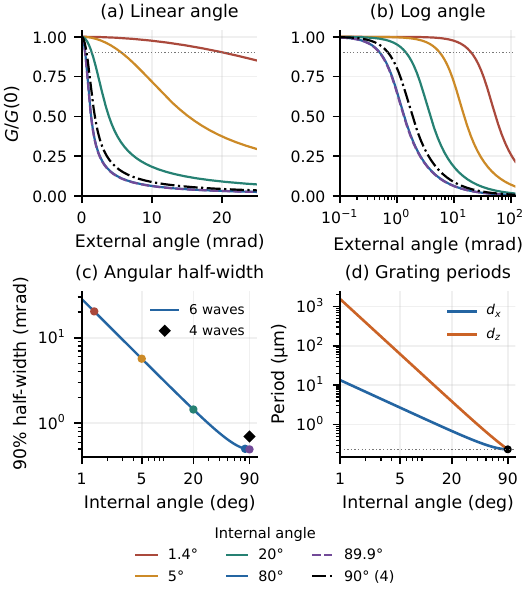}
\caption{Linear angular filtering at $m_r=50$ cm$^{-1}$ and $m_i/m_r=0.677$. (a,b) Maximum optical gain at $K_z=0$ versus external angle $\arcsin(K_x\lambda_0/2\pi)=\arcsin(nK_x/k_0)$ on linear and logarithmic scales, normalized to the respective on-axis gain. Here transverse momentum is conserved at the facet, whereas $\theta$ labels the internal resonant carrier direction. The black dash-dotted curve denotes the four-wave square resonance. (c) Angular half-width at which the growth first falls to 90\% of its on-axis value. (d) Physical periods $d_x,d_z$ versus internal angle, from Eq.~\eqref{eq:geometry}, with $\lambda_0=808$ nm and $n=3.424$. They approach the common square period of 236 nm.}
\label{fig:angles}
\end{figure}

The exact grating wave numbers are
\begin{equation}
 q_x=k_0\sin\theta,\qquad q_z=k_0(1-\cos\theta).
 \label{eq:geometry}
\end{equation}
Here $\theta$ is the \emph{internal} angle of the scattered waves relative to the axis. The periods satisfy $d_x/d_z=\tan(\theta/2)$. In the laser, the directions are $\bm e_{\pm,0}=(0,\pm1)$ and $\bm e_{\pm,\sigma}=(\sigma\sin\theta,\pm\cos\theta)$, with $\sigma=\pm1$. The grating couples each axial wave symmetrically to the two tilted members of its triad. At exactly $90^\circ$ the tilted directions coincide pairwise, and the two axial waves are coupled to the same two transverse waves. This requires four, not six, distinct carrier waves.

Let $J_3$ be the adjacency matrix of a triad (the off-diagonal entries connecting the axial wave to each tilted wave are unity). The six-wave matrix is $J_6=\operatorname{diag}(J_3,J_3)$, while the square graph is
\begin{equation}
 J_4=\begin{pmatrix}0&0&1&1\\0&0&1&1\\1&1&0&0\\1&1&0&0\end{pmatrix}.
\end{equation}
The unsaturated optical growth is given by the largest real part of an eigenvalue of $cJ-\ii\operatorname{diag}\delta_j$, with
\begin{equation}
 \delta_j(\bm K)=\bm e_j\cdot\bm K+
 \frac{K^2-(\bm e_j\cdot\bm K)^2}{2k_0}.
 \label{eq:detune}
\end{equation}
The diffraction approximation in Eq.~\eqref{eq:detune} is local to each carrier direction, not restricted to small $\theta$.

Figure~\ref{fig:angles} illustrates how the angular half-width decreases as the transverse velocity $v_g\sin\theta$ increases. At fixed coupling it decreases from 20.3 mrad at $1.4^\circ$ to 0.50 mrad at $80^\circ$, a factor of about 40. The four-wave square limit has a 0.70-mrad width, slightly broader than the formal six-wave limit (0.496 mrad at $89.9^\circ$). At zero momentum their gains are $2m_r$ and $\sqrt{2}m_r$, respectively. The difference reflects the change in coupling topology when two pairs of carriers merge. At the square limit both lattice periods reach 236 nm [Fig.~\ref{fig:angles}(d)], roughly one tenth of the $2.39\,\mu$m carrier diffusion length (SM, Sec.~S5). These linear angular widths describe gain selectivity rather than the emitted divergence of the nonlinear laser. In the six-wave geometry, its small-momentum dissipative curvature at fixed $c$ grows as $\sin^2\theta$; this increases the restoring action on transverse perturbations without requiring the final beam to become narrower than its aperture diffraction limit.

\section{Stability of the saturated field}

Carrier-induced phase modulation competes with the transverse filtering of the grating. We include the evolving carrier inversion in the homogeneous gain-saturated state and seek perturbations proportional to $\exp(\lambda t+\ii\bm K\cdot\bm r)$. The sign of $\operatorname{Re}\lambda$ distinguishes growth from decay, while $|\operatorname{Im}\lambda|/2\pi$ is the oscillation frequency. The full class-B matrix and additional spectra are given in Supplemental Material (SM), Sec.~S1.

\begin{figure*}[!t]
\includegraphics[width=.98\textwidth]{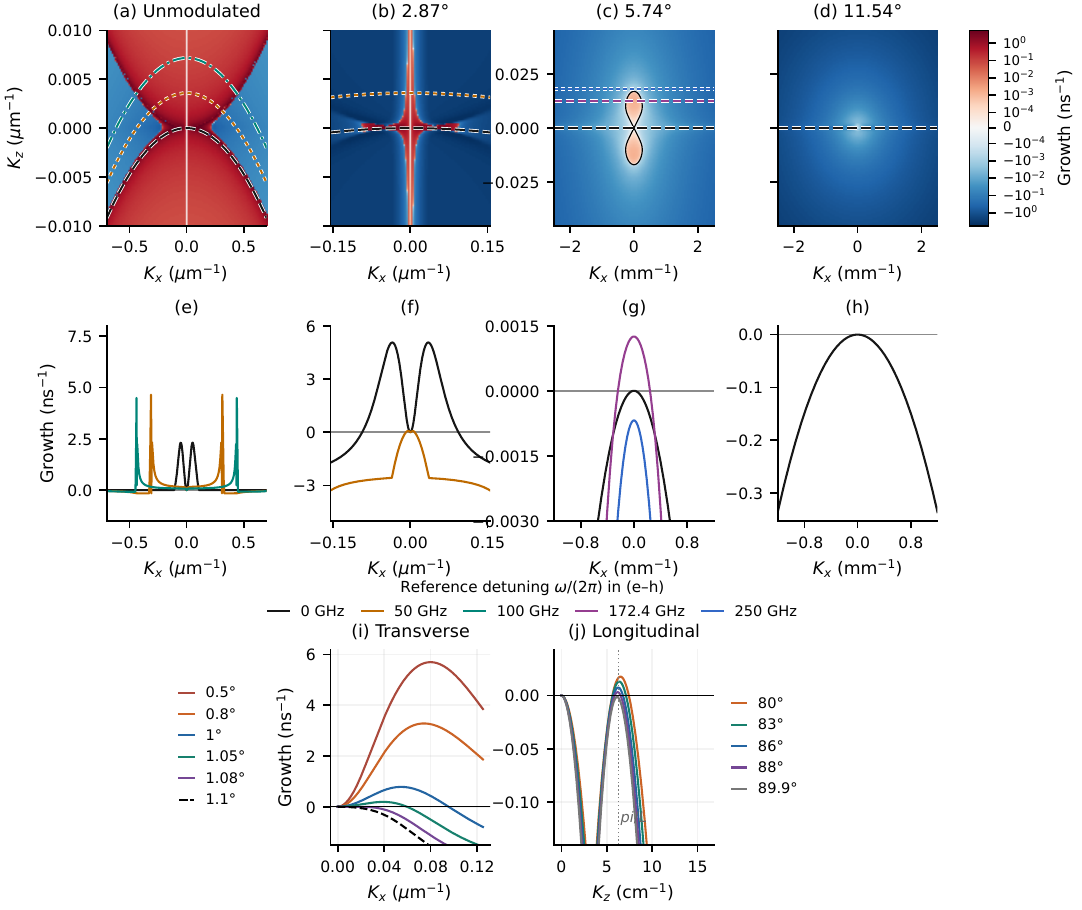}
\caption{Class-B temporal stability of nonzero saturated homogeneous fields. (a--d) Maximum growth $\max_j\operatorname{Re}\lambda_j(K_x,K_z)$ for the unmodulated medium (two axial waves) and six-wave fields at $\theta=2.87^\circ,5.74^\circ,11.54^\circ$ ($q_x/k_0=0.05,0.1,0.2$) and $m_i/m_r=-2.5,-0.3,0.25$, respectively. Dashed contours follow the uncoupled axial dispersion $K_z=\omega/v_g-K_x^2/(2k_0)$. (e--h) Growth along these contours at reference detunings $\omega/(2\pi)=0,50,100$ GHz (e); $0,50$ GHz (f); $0,172.4,250$ GHz (g); and $0$ GHz (h). These detunings label cuts, not the actual eigenmode frequencies. The narrow unstable region is resolved using mm$^{-1}$ for $K_x$ in (c,d,g,h), instead of $\mu$m$^{-1}$ in (a,b,e,f); the cuts (g,h) span $\pm1.2$ mm$^{-1}$ within the wider maps (c,d). The cuts in (g) pass through the center, the sampled maximum of the positive-$K_z$ unstable lobe (black boundary), and beyond it. (i,j) Purely transverse ($K_z=0$) and longitudinal ($K_x=0$) spectra at $m_i/m_r=0.677$; the dotted vertical line denotes $\pi/L$. Common material parameters are given in Table~\ref{tab:cavity}. All spectra are computed without facet boundaries.}
\label{fig:classbcompare}
\end{figure*}

The maps in Fig.~\ref{fig:classbcompare}(a--h) reveal how the broad instability of the unmodulated field contracts under the combined changes of angle and complex coupling. At $q_x/k_0=0.05$ the instability is concentrated near the axial reference dispersion; at $q_x/k_0=0.1$ narrow off-resonant islands of positive growth remain. At $q_x/k_0=0.2$ with $m_i/m_r=0.25$, the sampled finite-momentum modes in the displayed window decay. To isolate the effect of angle, we next hold the complex coupling fixed.

Near $K_x=0$ the symmetric triad mode has a complex transverse diffusion coefficient
\begin{equation}
 D_x=\frac{\sin^2\theta}{2\sqrt{2}c}
       +\frac{\ii}{2k_0}(1-\sin^2\theta/2).
\label{eq:triaddiff}
\end{equation}
The real part of Eq.~\eqref{eq:triaddiff} describes angular selection; its imaginary part describes phase dispersion. Carrier-induced amplitude--phase coupling (linewidth enhancement factor $h$) changes the long-wave phase exponent to $-v_gD_\phi K_x^2$, with $D_\phi=\operatorname{Re}D_x-h\operatorname{Im}D_x$. Provided the amplitude--carrier subsystem is stable, the long-wave transverse phase becomes stable for $D_\phi>0$. This gives
\begin{equation}
 \sin^2\theta_c=\frac{h/k_0}{(m_r+hm_i)/(\sqrt{2}|c|^2)+h/(2k_0)}.
 \label{eq:minangle}
\end{equation}
At fixed $m_r$, the coupling contribution is maximal for $m_i/m_r=(\sqrt{1+h^2}-1)/h$: positive $m_i$ reduces $\operatorname{Im}D_x$ and opposes the destabilizing phase curvature. For $h=2.5$ the optimum is 0.677. With $m_r=50$ cm$^{-1}$, Eq.~\eqref{eq:minangle} predicts $\theta_c=1.09^\circ$ ($1.48^\circ$ for a purely dissipative grating), independently of aperture aspect ratio in the bulk long-wave approximation. A carrier-density grating alone instead gives $m_i/m_r=-h$ in our convention. For $m_r>0$ and $h>1$ this makes $m_r+hm_i<0$, unfavorable for the bulk phase mechanism, although finite-aperture mode selection remains possible (SM, Sec.~\ref{sec:directpilot}).

The numerical eigenvalues confirm the long-wave prediction at the reference coupling [Fig.~\ref{fig:classbcompare}(i)]. The most unstable purely transverse exponent decreases from $3.29$ ns$^{-1}$ at $0.8^\circ$ to $0.785$ ns$^{-1}$ at $1^\circ$ and $0.0071$ ns$^{-1}$ at $1.08^\circ$. At $1.09^\circ$ and above no positive purely transverse growth was found in the sampled range for this coupling. At weaker coupling, however, finite-momentum instability can survive above $\theta_c$ (SM, Sec.~S1). The small-$K_x$ expansion requires $|K_x\sin\theta|\ll\sqrt{2}|c|$.

A different instability can appear in the longitudinal spectrum [Fig.~\ref{fig:classbcompare}(j)]. At $86^\circ$ the positive growth near $K_z=6.26$ cm$^{-1}$ is weak, about $0.0074$ ns$^{-1}$, with frequency $4.90$ GHz. Its growth time is about 135 ns. The momentum is close to $\pi/L$, but the homogeneous calculation does not determine the eigenmodes of a reflecting cavity. The four-wave homogeneous spectrum at exact square symmetry is invariant under interchange of $x$ and $z$; no positive finite-momentum exponent was sampled at $90^\circ$. The near-square four-envelope single-Bloch-wave spectra and mixed-momentum instabilities are discussed in SM, Sec.~S1. Transverse phase diffusion predicts a lower stabilization angle, while the longitudinal sidebands depend on the stationary field and the reflecting boundaries of the finite cavity.

\section{Finite-cavity simulations}

The grating redirects light across a laser of length $L$ and width $W$, while the facets return the corresponding waves. In length-scaled time $s=v_gt$ the six optical envelopes satisfy
\begin{align}
\partial_s A_j={}&-\bm e_j\cdot\nabla A_j+
\frac{\ii}{2k_0}(\bm e_j^\perp\cdot\nabla)^2 A_j\nonumber\\
&+[(1-\ii h)N-\gamma-\sqrt{2}m_r]A_j
+c\sum_l(J_6)_{jl}A_l ,
\label{eq:rhombic_cavity}
\end{align}
with $\bm e_j^\perp=(e_{jz},-e_{jx})$. In Eq.~\eqref{eq:rhombic_cavity} we subtract the maximum real coupling eigenvalue $\sqrt{2}m_r$ to compare at fixed excess material gain. The carrier inversion satisfies
\begin{equation}
 v_g\tau_N\partial_s N=p-N(1+I)+L_D^2\nabla^2N,
\quad I=\sum_j|A_j|^2,
\label{eq:carrier}
\end{equation}
In Eq.~\eqref{eq:carrier}, $L_D^2=D_N\tau_N$, $I$ is dimensionless, and $N$ and the pump $p$ are expressed in gain-equivalent units (cm$^{-1}$). The shared inversion neglects carrier gratings induced by interference of distinct optical carriers. A direct two-envelope calculation at small angle retaining intra-envelope interference is described in SM, Sec.~\ref{sec:directpilot}. The optical directions are reflected specularly at the end and side facets, with real field reflection amplitudes $\sqrt{R}$. These idealized, angle-independent facet coefficients and the gain normalization are modeling choices; numerical and material details are given in SM, Secs.~S2--S5.

\begin{table}[b]
\caption{Reference cavity parameters. Optical gain, loss and modulation are field coefficients in cm$^{-1}$. The $R_j$ are power reflectivities (real field amplitudes $\sqrt{R_j}$); indices $1,2,x$ denote the rear, output, and side facets.}
\label{tab:cavity}
\begin{ruledtabular}
\begin{tabular}{lc}
Parameter&Value\\\hline
$L,W$&5 mm, 200 $\mu$m\\
$\lambda_0,n,n_g$&808 nm, 3.424, 3.424\\
$h$&2.5\\
$p$&12 cm$^{-1}$ (gain-scaled)\\
$\gamma$&2.13 cm$^{-1}$\\
$m_r$&50 cm$^{-1}$\\
$R_1,R_2,R_x$&1, 0.3, 0.95\\
$\tau_N$&2.2 ns\\
$D_N$&26 cm$^2$/s\\
$L_D$&2.39 $\mu$m\\
\end{tabular}
\end{ruledtabular}
\end{table}

\begin{figure*}[!t]
\includegraphics[width=.90\textwidth,height=.68\textheight,keepaspectratio]{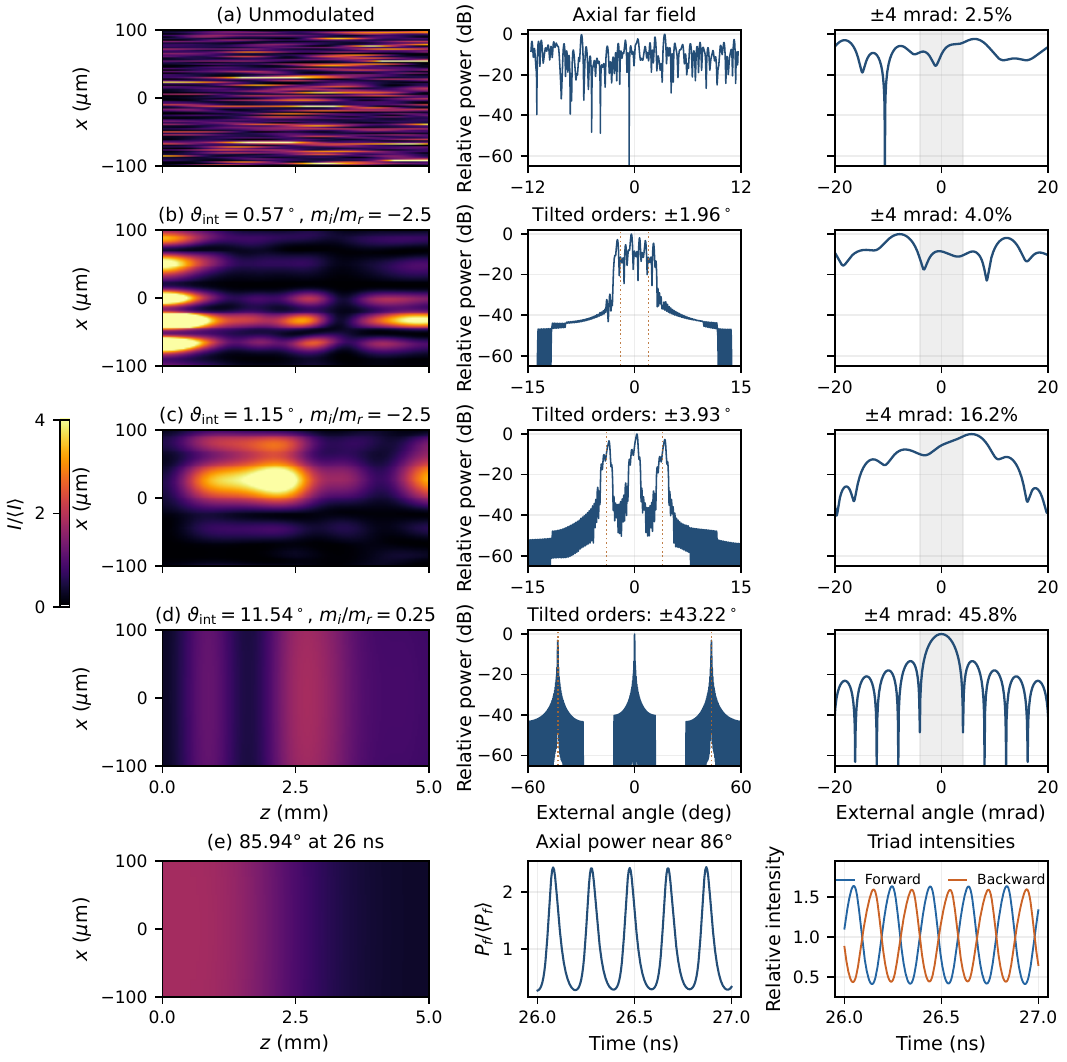}
\caption{Transverse smoothing and longitudinal modulation. \textit{(a--d) Short-time noise-start tests} on $100\times500$ at 2 ns for the unmodulated reference and six-wave resonances at $0.57^\circ,1.15^\circ,11.54^\circ$, with $m_i/m_r=-2.5,-2.5,0.25$, respectively. Left: total envelope intensity normalized to its spatial mean (clipped at four). Center and right: peak-normalized estimated forward angular power and its axial part; percentages denote forward propagating power in $\pm4$ mrad. Propagating directional powers are summed incoherently and weighted by their axial direction cosines. \textit{(e) Separate refined six-wave sweep} at $m_i/m_r=0.677$: intensity at 26 ns ($\theta=85.94^\circ$), axial power and the spatially integrated forward and backward triad intensities during 26--27 ns, normalized to their respective means. The high-angle example uses $8\times10240$.}
\label{fig:filaments}
\end{figure*}

The unmodulated laser develops narrow filaments [Fig.~\ref{fig:filaments}(a)]. Shallow-angle gratings with negative $m_i/m_r$ broaden these structures. At $11.54^\circ$ with positive $m_i/m_r$ the bulk transverse RMS variation falls from 79\% to 1.2\%, and the estimated fraction of forward power in $\pm4$ mrad increases from 2.5 to 45.8\%. Here the tilted orders are included in the denominator. Panels (a--d) illustrate morphology, not a controlled angle scan; Sec.~\ref{sec:brightness} gives the long-time comparison at fixed coupling. The longitudinal RMS of the transversely averaged intensity is 39.5\% in (d) and 57.8\% in (e), the latter dominated by a broad gradient. Panel (e) exhibits strong temporal modulation with little transverse variation.

For longer runs we keep $m_i/m_r=0.677$ fixed, retain full directional diffraction, and either hold $\theta$ fixed or vary it smoothly while continuing the field and carriers. We define $P_f=(1-R_2)\langle|A_{+,0}(x,L)|^2\rangle_x$. The transverse intensity variation $C_x$ is its instantaneous transverse coefficient of variation, averaged in time; the temporal power variation $C_t$ is the detrended RMS of $P_f$ divided by its mean. A normalized measure of the coherence of the axial envelope is
\begin{equation}
 \mathcal C=\frac{|\langle A_{+,0}(x,L)\rangle_x|^2}
 {\langle |A_{+,0}(x,L)|^2\rangle_x}.
\end{equation}
This quantity is the fractional power in the spatially uniform aperture mode. We denote its power-weighted temporal mean by $\mathcal C_w=\overline{P_f\mathcal C}/\overline{P_f}$.

\subsection{Small angles: transverse instability}
Strong lateral breakup persists at $1^\circ$ for different noise seeds and after starting from a smooth state. At $1.1^\circ$ a first-order upwind test (25 ns) gave $C_x=2.43\%$ and $\mathcal C=85.4\%$. In second-order noise-start tests (30 ns, SM, Sec.~S3), however, the 20--30 ns statistics at $1^\circ$ and $1.1^\circ$ give $C_x=67\%$ and 52\%, and power-weighted coherences of 36\% and 48\%. At $3^\circ$--$11.54^\circ$ the transverse intensity becomes nearly uniform and coherence exceeds 99.86\%. The bulk angle of $1.09^\circ$ thus sets a characteristic scale rather than a precise finite-cavity threshold. Descending ramps exhibit delayed crossings near $0.92^\circ$.

One might expect the critical angle to be the geometric angle $\arctan(W/2L)$, which is $1.15^\circ$ in our reference cavity. To test this, we varied $W$ and $L$ independently. A $2.5$-mm-long, 200-$\mu$m-wide laser remains smooth at $1.6^\circ$, below its geometric angle of $2.29^\circ$. Conversely, the $5$-mm-long, 100-$\mu$m-wide laser and the $10$-mm-long, 200-$\mu$m-wide laser both break up at $0.8^\circ$, above their geometric angle of $0.57^\circ$. Thus the diagonal alone does not determine the boundary; the bulk coupling criterion provides a more relevant scale, although the finite-cavity threshold need not coincide with it. The ramp histories, fixed-angle holds, geometry comparison, and transverse-grid checks are given in SM, Sec.~S3.

Even a weak grating can produce a coherent beam. At $1.5^\circ$ with $m_r=2$ cm$^{-1}$ and $m_i/m_r=0.677$, both the six-wave and direct two-envelope models yield a smooth axial field ($\mathcal C_w>99.99\%$, 5--10 ns). The latter includes interference of diffraction orders within each envelope and gives about 18\% less useful power on the matched longitudinal grid. This qualitative agreement, for a commensurate cavity with ideal lateral reflection, supports the small-angle mechanism without assuming negligible carrier interference (SM, Sec.~\ref{sec:directpilot}).

\subsection{Longitudinal dynamics in transversely coherent states}
The grating suppresses transverse modal competition without necessarily removing the longitudinal mode spectrum. In the refined six-wave sweep from $80^\circ$ to $89.9^\circ$, the strongest power variations occur around $86$--$87^\circ$: $C_t\simeq72$--75\%, while $C_x\simeq0.24\%$ and $\mathcal C>99.99\%$ on the eight sampled transverse points. The dominant frequency is about 5 GHz, and the forward and backward triad intensities vary nearly in antiphase. A four-envelope reverse sweep also exhibits temporal modulation with small transverse contrast (SM, Fig.~\ref{fig:largeonset} and Sec.~S4).

Fixed-angle continuations start from the sweep state at $85.94^\circ$. With second-order longitudinal transport and $N_z=5120$ the power RMS remains about 88\% over 20--30 ns, but at $N_z=2560$ it falls below 1\%, with little change on halving the time step or doubling $N_x$. Noise-start tests at $86^\circ$ on other grids also exhibit decay. The nearly uniform transverse field is common to these trajectories. The multiline optical-envelope spectrum in the oscillatory case has a spacing of about 5.05 GHz (Fig.~\ref{fig:longmodes}); a nearly stationary trajectory on the coarser grid instead has a single dominant line.

The spacing can be understood from the symmetric triad: its dominant coupling eigenvector is proportional to $(\sqrt{2},1,1)$, giving equal optical weights to the axial wave and the two tilted waves together. The slope of its optical dispersion at zero momentum is thus $\bar v_z=v_g(1+\cos\theta)/2$ for the forward triad. An approximate longitudinal free spectral range is
\begin{equation}
 \Delta f_{\rm L}\simeq\frac{\bar v_z}{2L}
 =\frac{v_g(1+\cos\theta)}{4L}.
 \label{eq:fsr}
\end{equation}
For $3^\circ$, $5^\circ$, and $11.54^\circ$ we observe spectral spacings of approximately 8.8, 8.8, and 8.7 GHz, close to the values of 8.75, 8.74, and 8.67 GHz from Eq.~\eqref{eq:fsr}. At $85.94^\circ$ the estimate is 4.69 GHz, the bulk calculation near $86^\circ$ gives 4.90 GHz, and the nonlinear cavity spectrum yields 5.05 GHz. In the formal six-wave limit $\theta\to90^\circ$, Eq.~\eqref{eq:fsr} gives 4.38 GHz, half the unmodulated axial spacing. This agreement in scale and angle dependence supports longitudinal resonance beating as the origin of the temporal modulation, although nonlinear modulation sidebands and individually lasing cavity modes cannot be distinguished solely from these spectra.

Longitudinal modulation amplitudes are sensitive to parameters, preparation, and numerical transport. Weak growth or damping rates can change sign under upwind discretization; selected finite-cavity eigenmodes and empirical decay rates are compared in SM, Secs.~S1, S3, and S4. The key distinction is that large temporal power variations can coexist with a narrow, transversely coherent beam.

\subsection{Transverse brightness and useful output power}
\label{sec:brightness}

A laterally coherent output concentrates power into a narrow far-field lobe. The first diffraction zero of a uniform 200-$\mu$m aperture is at $\lambda_0/W=4.04$ mrad (full width at half maximum 3.58 mrad); its ideal sinc-squared central lobe contains 90.3\% of the power. We define useful axial power $P_4(t)=P_f(t)F_4(t)$, where $F_4$ is the axial-envelope angular power fraction within $\pm4$ mrad. The normalized on-axis angular power density of the axial envelope, per unit aperture width and per external mrad, is
\begin{equation}
 B_0=\frac{W}{1000\lambda_0}P_f\mathcal C.
 \label{eq:b0}
\end{equation}
At fixed aperture and wavelength, $B_0$ measures transverse coherence weighted by emitted power. We compare time-averaged $P_4$ and $B_0$ with their values in an unmodulated two-wave reference.

\begin{figure}[!t]
\includegraphics[width=\columnwidth]{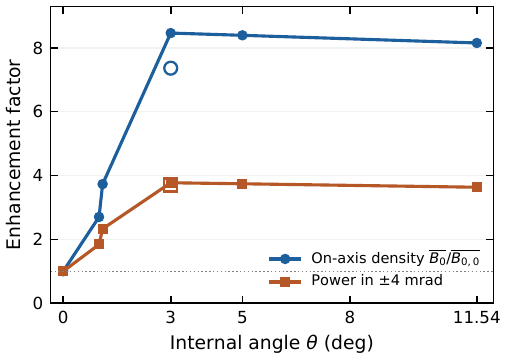}
\caption{Enhancement of on-axis angular power density and useful axial power within $\pm4$ mrad, averaged over 20--30 ns. Filled symbols: noise seed 42, six-wave model at $m_i/m_r=0.677$ and unmodulated two-wave reference at zero angle; open symbols at $3^\circ$: seed 43 with its own unmodulated reference. All use $128\times400$, $\Delta t=0.5$ ps and the reference excess gain. Lines guide the eye.}
\label{fig:brightness}
\end{figure}

Figure~\ref{fig:brightness} shows that the improvement saturates once transverse coherence is recovered. In the unmodulated reference, only 11.8\% of axial power lies within $\pm4$ mrad; at $3^\circ$ the fraction is 90.4\%, essentially the uniform-aperture limit. The total axial power decreases to about half its unmodulated value, as expected from the symmetric triad eigenvector $(\sqrt{2},1,1)$, which shares its power equally between the axial component and the two tilted orders together. Nevertheless, the useful axial power and on-axis density rise by factors of 3.77 and 8.46. At $5^\circ$ and $11.54^\circ$ the corresponding factors are 3.74 and 8.39, and 3.63 and 8.15. An independent seed at $3^\circ$ gives factors of 3.70 and 7.36. Refining the unmodulated reference from $N_x=128$ to 256 gives a density enhancement of 7.61 using the same structured result; its absolute density is nearly seed independent (0.2457 and 0.2455). The transverse improvement thus persists in a strongly time-dependent regime ($C_t=64$--79\%), with power-weighted coherence above 99.86\%.

These are normalized lateral brightness measures at equal reference excess material gain, not absolute radiance at equal electrical current. Longitudinal convergence of the power fluctuations remains to be tested at the grid used in Fig.~\ref{fig:brightness}; seed, time-window, and reference-grid comparisons are given in SM, Sec.~S3.

\section{Discussion and conclusions}

Increasing the scattering angle strengthens angular gain discrimination and phase stabilization. The lower stability angle depends on the complex coupling rather than solely on the cavity diagonal. Once the axial beam reaches the aperture diffraction limit, stronger discrimination need not increase its brightness. The curvature in Eq.~\eqref{eq:triaddiff} instead suggests greater tolerance to transverse pump or index variations and to wider apertures. This hypothesis remains to be tested in nonuniform cavities; longitudinal disorder need not follow the same trend.

A grating can suppress filaments and lock the phase across the aperture without forcing single-frequency operation. Longitudinal spectral spacings persist near the square resonance, while modulation amplitudes vary strongly. Rotation by $90^\circ$ interchanges longitudinal and transverse propagation at square bulk symmetry, but not in an elongated reflecting cavity. The four-wave endpoint is a useful symmetry test, not a prerequisite for bright emission.

The design tradeoff is between discrimination, robustness, extraction, and manufacturability. Side-facet losses matter increasingly at large angles (SM, Sec.~S4). The square grating period of 236 nm is far below the $2.39\,\mu$m carrier diffusion length, favoring material patterning or isolation. At $1.5^\circ$, the transverse period is about $9\,\mu$m and diffusion is less restrictive. Micron-scale gratings therefore deserve particular attention, although the achievable complex coupling from patterned current remains to be established.

\section*{Data availability}
The data, processed angular and time-history diagnostics, and numerical scripts supporting the findings of this study are available from the authors upon reasonable request.

\begin{acknowledgments}
K.S. acknowledges support from the Research Council of Lithuania (LMTLT), under the Lithuania--Taiwan bilateral project, agreement No. S-LT-TW-26-14. \mbox{C.-Y.C.} acknowledges support from the National Science and Technology Council (NSTC), Taiwan, R.O.C., under the Taiwan--Lithuania bilateral project, agreement No. NSTC-115-2923-M-239-001-MY2. R.H., M.B., and K.S. acknowledge support from the Spanish Ministry of Science and Innovation (MCIN/AEI) under Grant PID2022-138321NB-C21.
\end{acknowledgments}

\FloatBarrier
\clearpage
\begin{center}
{\Large\bfseries Supplemental Material}\par
\vspace{3pt}
\end{center}

\setcounter{section}{0}
\setcounter{subsection}{0}
\setcounter{figure}{0}
\setcounter{table}{0}
\setcounter{equation}{0}
\renewcommand{\thesection}{S\arabic{section}}
\renewcommand{\thefigure}{S\arabic{figure}}
\renewcommand{\thetable}{S\arabic{table}}
\renewcommand{\theequation}{S\arabic{equation}}
\section{Homogeneous-field stability}
The stability of a gain-saturated field is distinct from angular gain selection in an amplifier. For general background on pattern-forming instabilities and phase dynamics, see Refs.~\cite{cross93,staliunasbook,aranson02}. To analyze the stability of the gain-saturated field, we include the saturation of the gain and the dynamics of the carrier inversion.
The optical matrix for a perturbation with wave vector $\bm K$ is
\begin{equation*}
\begin{aligned}
H(\bm K,N)={}&cJ-m_r\rho(J)\mathbb I+[(1-\ii h)N-\gamma]\mathbb I\\
&-\ii\operatorname{diag}\delta_j(\bm K).
\end{aligned}
\end{equation*}
Here $J$ couples the resonant waves, $\rho(J)$ is its largest eigenvalue, $h$ is the linewidth enhancement factor, and $\gamma$ is the common field loss. The detuning of each wave is
\[
\delta_j=\bm e_j\cdot\bm K+\frac{K^2-(\bm e_j\cdot\bm K)^2}{2k_0}.
\]
The first term is due to propagation along the wave direction and the second to diffraction perpendicular to it. For a forward triad the directions $\bm e_j$ are $(0,1)$ and $(\pm q_x/k_0,\sqrt{1-(q_x/k_0)^2})$. The six-wave spectra in Fig. 3 of the main text include also the three opposite directions, with $J=\operatorname{diag}(J_3,J_3)$ and equal intensity in the two triplets. The unmodulated reference has two axial directions $(0,\pm1)$, $J=0_{2\times2}$, and equal intensities $|a_+|^2=|a_-|^2=I_s/2$. The pump is $p$ and the carrier relaxation length is $T_N=v_g\tau_N$. For the homogeneous system, the nonzero stationary field $\bm a$ is proportional to the dominant eigenvector, with inversion $N_s=\gamma$ and total intensity $I_s=p/\gamma-1$. We work in the frame rotating at the frequency of this state. Its optical eigenvalue $\lambda_s$ in the length-scaled equations is purely imaginary. Linearizing in the field and the inversion gives the class-B matrix
\begin{equation}
\mathcal M=\begin{pmatrix}H_+-\lambda_s\mathbb I&0&(1-\ii h)\bm a\\0&(H_--\lambda_s\mathbb I)^*&(1+\ii h)\bm a^*\\-N_s\bm a^\dagger/T_N&-N_s\bm a^T/T_N&-b_N\end{pmatrix},
\end{equation}
where $H_\pm=H(\pm\bm K,N_s)$ and $b_N=(1+I_s)/T_N+D_NK^2/v_g$. Physical growth rates are $v_g\operatorname{Re}\mathrm{eig}(\mathcal M)$.

For the symmetric triplet, the long-wave curvature is given in the expression for $D_x$ in the main text; the phase exponent follows from eliminating amplitude and carrier perturbations at small $K_x$. The first term of $D_x$ arises from coupling to the antisymmetric tilted-wave combination. The second describes their ordinary diffraction together with that of the axial wave. For $r=m_i/m_r$, the coupling contribution to $D_\phi$ is proportional to $(1+hr)/(1+r^2)$. If $m_r+hm_i\leq0$, the coupling cannot stabilize long-wave transverse phase perturbations. At the reference $r=0.677$ the continuum threshold is $1.08648^\circ$. At $r=0,-0.3,0.25$ the corresponding thresholds are $1.48^\circ,3.08^\circ,1.19^\circ$, respectively. This calculation assumes a stable amplitude--carrier subsystem. The expansion is local in momentum, $|K_x\sin\theta|\ll\sqrt{2}|c|$. As shown more generally for periodically modulated nonlinear systems \cite{kumar15}, suppression of a long-wave instability does not exclude a finite-wave-number instability. In the present system, for $m_r=0.5$ cm$^{-1}$ and $r=0.677$, the phase criterion gives $\theta_c=0.109^\circ$, but at $0.159^\circ$ the full matrix still predicts a positive growth of $3.02$ ns$^{-1}$ near $K_x=1586$ cm$^{-1}$. At $m_r=2$ cm$^{-1}$, the corresponding maximum at $\theta=0.227^\circ$ is $1.04$ ns$^{-1}$ ($\theta_c=0.217^\circ$). At $m_r=5,10,25,50$ cm$^{-1}$, no positive purely transverse exponents were sampled at $\theta_c+0.05^\circ$ over $0.05\leq K_x\leq12000$ cm$^{-1}$. The finite-momentum checks are summarized in Table~\ref{tab:weak}; the remaining parameters are fixed as in Table~\ref{tab:cavity}.
\begin{table}[!t]
\caption{Finite-momentum test of the phase criterion at $m_i/m_r=0.677$. The growth is the largest sampled transverse exponent above $\theta_c$ over $0.05\le K_x\le12000$ cm$^{-1}$. A dash in the positive-growth column means that no positive growth was sampled. The test angles are $\theta_c+0.05^\circ$, except for $m_r=2$ cm$^{-1}$, where the tabulated test is at $\theta_c+0.01^\circ$.}
\begin{ruledtabular}
\begin{tabular}{rrrr}
$m_r$ (cm$^{-1}$)&$\theta_c$ (deg)&Test $\theta$ (deg)&Positive growth (ns$^{-1}$)\\
\hline
0.5&0.109&0.159&3.02\\
1&0.154&0.204&1.55\\
2&0.217&0.227&1.04\\
5&0.344&0.394&--\\
10&0.486&0.536&--\\
25&0.768&0.818&--\\
50&1.086&1.136&--\\
\end{tabular}
\end{ruledtabular}
\label{tab:weak}
\end{table}

The homogeneous six-wave state has two independent triplets with equal total intensity; relative phases and power partition at fixed total power are neutral at zero momentum. The four-wave square graph has a different stationary state, with equal amplitudes in its four directions. At $90^\circ$ it obeys $x/z$ exchange symmetry in the bulk. Near the square endpoint, the four-envelope optical matrix at a single axial Bloch momentum $Q$ uses detunings
\begin{align}
\delta_{A_\pm}&=\pm Q-q+K_x^2/(2k_0),\\
\delta_{B_\pm}&=\pm K_x+(Q^2-q^2)/(2k_0),
\end{align}
where $q=k_0\cos\theta$. We choose $Q$ to maximize the unsaturated gain at $K_x=0$ and use the two optical sidebands at $Q\pm K_z$ in the class-B matrix. The gain compensation is then the real part of this optical reference eigenvalue. This calculation is about a \emph{single} saturated Bloch wave, not a simultaneous saturated standing superposition of the two longitudinal components.

\begin{figure}[!t]
\includegraphics[width=\columnwidth]{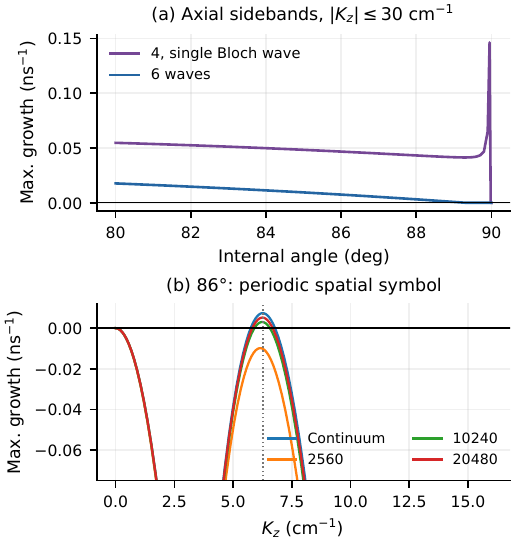}
\caption{Additional homogeneous eigenvalue calculations. (a) Maximum growth among purely axial sidebands $0<|K_z|\leq30$ cm$^{-1}$ for six independent waves and the four-envelope single-Bloch-wave reference. Changes of reference branch may cause discontinuities; this is not the complete four-envelope spectrum. (b) Effect of the periodic upwind spatial symbol on the six-wave spectrum at $86^\circ$, for $L=5$ mm; $N_z$ labels grid resolution. This is not a finite-cavity eigenanalysis.}
\label{fig:bulkmore}
\end{figure}

The continuum axes were sampled from $0.05$ to $12000$ cm$^{-1}$; additional mixed-momentum and near-reference sideband scans were also performed. For $m_r=50$ cm$^{-1}$ and $r=0.677$, positive purely transverse growth is absent in the sampled six-wave spectra at $\theta\geq1.09^\circ$. Weak longitudinal instability may remain even at small angles, at high temporal frequency. At $86^\circ$, the main low-momentum axial peak (maximized over momentum) has growth $+0.00741$ ns$^{-1}$ and frequency 4.90 GHz. The four-envelope single-reference peak in the near-reference window is $+0.0466$ ns$^{-1}$ at about 6.1 GHz. Near $90^\circ$, other competing sidebands of the four-envelope reference occur outside that window. Exactly at $90^\circ$ no positive eigenvalue is sampled at finite momentum; the global phase remains neutral. Mixed-momentum growth is possible even if both axial cuts show damping. For example, at $86^\circ$ the six-wave mixed spectrum has a positive exponent near $K_x=2.8$ cm$^{-1}$, corresponding to a transverse wavelength much larger than the 200-$\mu$m aperture. Finite rectangular standing-wave sampling is informative but cannot replace the reflecting boundary calculation.

The first-order upwind optical-transport spatial symbol adds a damping proportional to grid spacing, e.g., $v_g |e_{jz}|\Delta z K_z^2/2$ at small longitudinal momentum. For $K_z=\pi/L$ at $86^\circ$, the largest continuum growth is $+0.007398$ ns$^{-1}$, versus $-0.010286$, $+0.002977$ and $+0.005187$ ns$^{-1}$ at $N_z=2560,10240,20480$ [Fig.~\ref{fig:bulkmore}(b)]. These are periodic semidiscrete symbols; they do not include reflecting facets or splitting errors. At $1^\circ$ the periodic upwind symbol for $N_x=128$ also reduces transverse growth substantially, although the actual cavity simulations at this angle destabilize. The periodic symbol is therefore a diagnostic for numerical damping, not a quantitative prediction of the finite-cavity threshold. Stationary residuals and numerical derivative checks for the bulk matrix are available together with the numerical scripts.

\section{Initial filament calculations and numerical methods}
The prescribed facet reflectivities are an idealization, particularly for tilted fields outside the air light cone. In the short-time calculations of Fig.~\ref{fig:filaments}(a--d), independent Gaussian field quadratures of standard deviation $10^{-4}$ (seed 173) and initial inversion $N=p$ are used. The grid is $100\times500$, with $\Delta t=0.09137$ ps. Optical transport is first-order upwind, with specular directional reflection. Fourier transverse diffraction uses periodic indexing; the tilted waves retain the leading transverse diffraction term. Carrier diffusion is included in both directions with zero normal flux ($D_N=26$ cm$^2$/s, $\tau_N=2.2$ ns). The common snapshot is taken at 2 ns.

The short-time useful-power analysis also includes tests at $2.87^\circ$ and $5.74^\circ$ and a separate four-wave square control; all share the reference pump and the $100\times500$ grid. The square calculation uses longitudinal diffraction of the lateral envelopes and transport with specular directional reflection. Its gain compensation uses the square graph eigenvalue $2m_r$. In the short-time histories the axial power and the fraction $F_4$ are recorded from the near-field complex amplitude using a zero-padded discrete Fourier transform. For the averages we integrate the recorded $P_f$ and $P_fF_4$ separately in time, interpolating to the start of each prescribed interval. For the 1.5--2 ns window, the four cases in Fig.~\ref{fig:filaments}(a--d) give power-weighted axial fractions of 2.6, 28.1, 33.0, and 90.5\%. At $11.54^\circ$, the apparent useful-power enhancement is 15.5 over 1--2 ns and 41.5 over 1.5--2 ns; for the square control it is 4.5 and 33.2, respectively. These widely different factors arise from the nonstationary reference and structured outputs. Upwind damping, the approximation for tilted-wave diffraction, and the short observation time limit their quantitative interpretation. The long-time fixed-angle comparison in Fig.~\ref{fig:brightness} is used instead for the enhancement estimates.

\subsection{Long-time simulations}
The three completed six-wave ramps use the physical carrier parameters of Table~\ref{tab:cavity} and full directional diffraction. The original ramps use $8\times2560$ ($\Delta x=25\,\mu$m, $\Delta z=1.953\,\mu$m) and $\Delta t=0.5$ ps. The repeated $80^\circ$--$89.9^\circ$ sweep uses $8\times10240$ ($\Delta z=0.488\,\mu$m) and $\Delta t=0.25$ ps. We apply a symmetric split-step sequence using the exponentials of the semidiscrete operators. The first-order upwind transport and reflection operators are exponentiated using Fourier transforms of unfolded counterpropagating pairs; centered discrete diffraction, including the mixed derivative, uses periodic FFT indexing. The local coupling matrix exponential and a local carrier-dependent field gain are applied separately from transport. Carrier diffusion uses a discrete cosine transform with zero-flux boundaries; the carrier reaction at fixed intensity is integrated analytically. Exponentiating these operators does not remove the spatial numerical damping of the upwind discretization.

The target angle is updated every 0.01 ns, taking its prescribed ramp value at the middle of that block. Diagnostics are sampled every 0.005 ns. The six independently seeded complex envelopes are initialized to an overall RMS amplitude $10^{-4}$; their noise contains low Fourier modes and weak cellwise random noise. The ramps use random seed 42, but the finer discrete grid changes the noise realization. Every 0.005 ns an additive complex noise increment is applied with expected squared modulus $\sigma^2\Delta t_{\rm noise}$, where $\sigma=10^{-3}$ ns$^{-1/2}$ in normalized field-amplitude units. A fraction 0.9 of the noise power is placed in low spatial Fourier modes ($|m_x|\le3$, $|m_z|\le20$, with Gaussian spectral weights), and the rest in independent cellwise noise. This is a prescribed perturbation for stability testing, not a calibrated spontaneous-emission model.

The fixed-angle $86^\circ$ tests use the same physical parameters but completely band-limited noise (no independent cellwise component), consistently across their four grids. The small-angle geometry tests use $\Delta t=0.5$ ps and the same long-time directional propagation algorithm. The reference geometry is resolved with $N_x=128$ and $N_z=200$ or 400. Each geometry hold is measured over its final 5 ns. A fixed-angle hold starting from a smooth ramp state is not an independent noise-start realization.

\section{Angle sweeps and fixed-angle tests}
\begin{figure}[!t]
\includegraphics[width=\columnwidth]{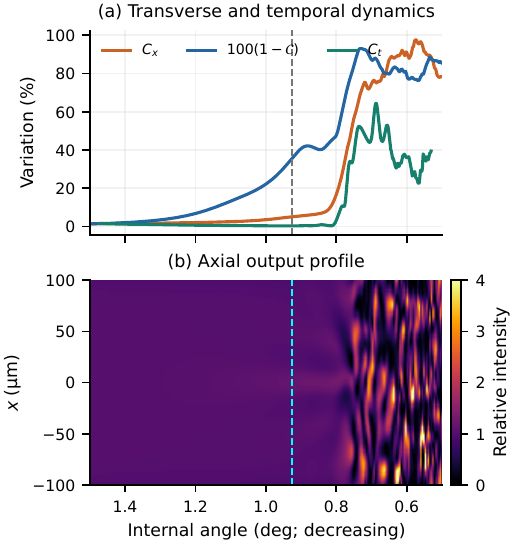}
\caption{Descending-angle ramp for the reference cavity on the finer $128\times400$ grid, $\Delta t=0.5$ ps. (a) Transverse output contrast $C_x$, coherence loss $100(1-\mathcal C)$, and detrended power RMS $C_t$ (1-ns moving windows). (b) Recorded front-facet axial intensity divided by its instantaneous lateral mean (clipped at four). The dashed line marks the persistent 5\%-contrast crossing at about $0.925^\circ$, an operational dynamic onset.}
\label{fig:onset}
\end{figure}
\begin{figure}[!t]
\includegraphics[width=\columnwidth]{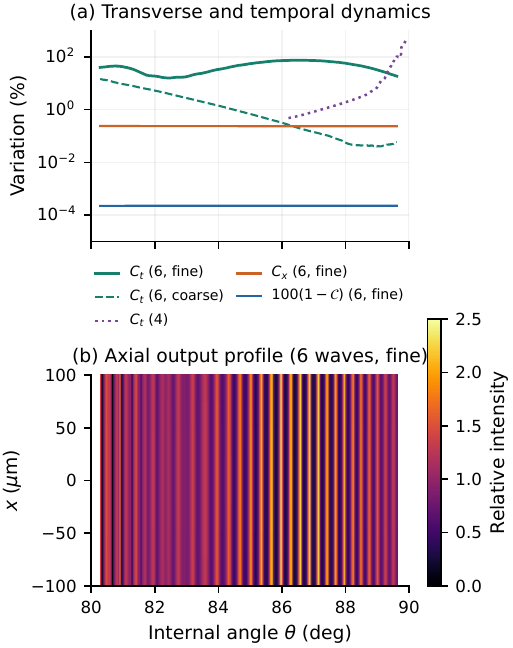}
\caption{Large-angle sweeps, complementary to Fig.~\ref{fig:onset}. (a) Detrended temporal power RMS $C_t$, transverse contrast $C_x$, and coherence loss $100(1-\mathcal C)$, evaluated in 2-ns windows. The fine six-wave sweep ($8\times10240$, $\Delta t=0.25$ ps) and the coarse six-wave sweep ($8\times2560$, $\Delta t=0.5$ ps) increase the angle from $80^\circ$ to $89.9^\circ$; the four-envelope sweep ($8\times8192$, $\Delta t=0.25$ ps) decreases it from $90^\circ$ to $86^\circ$. All use the reference coupling. (b) Front-facet axial intensity for the fine six-wave sweep, divided by its local 2-ns moving transverse-mean intensity to retain the rapid power oscillations. In contrast to the instantaneous normalization of Fig.~\ref{fig:onset}, the vertical stripes reveal temporal modulation while the field remains nearly uniform across the eight sampled transverse points.}
\label{fig:largeonset}
\end{figure}

\begin{figure*}[!t]
\includegraphics[width=.78\textwidth]{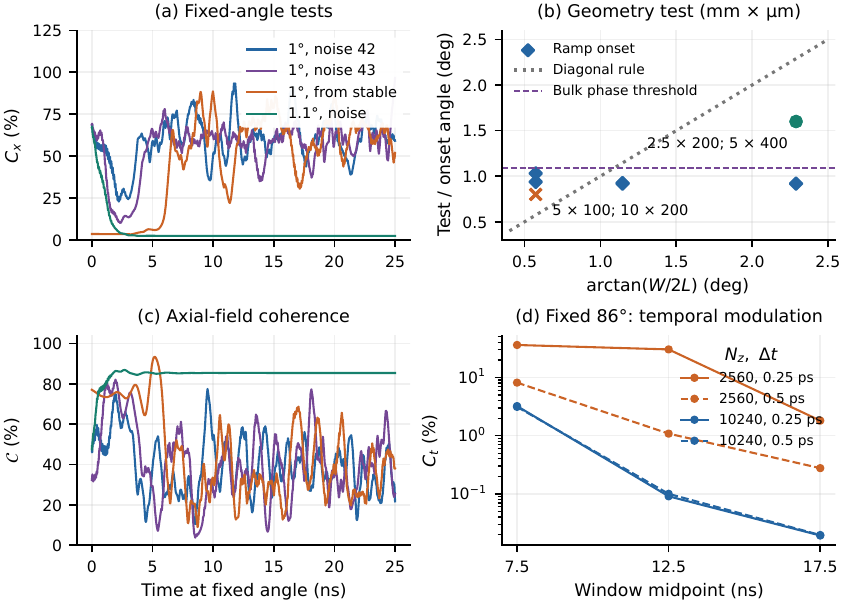}
\caption{Fixed-angle and geometry tests. (a,c) Reference cavity: time measured from the beginning of each fixed-angle hold, with two noise seeds at $1^\circ$, one hold approached from a smooth state, and a $1.1^\circ$ noise-start run. Curves show 0.5-ns moving means of the instantaneous values. (b) Test angles versus geometric diagonal angle: green circles mark low transverse contrast (about 1\%), orange crosses strong breakup (above 50\%); diamonds mark persistent 5\% crossings during decreasing-angle ramps. Overlapping test points are labeled jointly. The diagonal rule (dotted) and bulk phase criterion (dashed) differ. (d) Fixed $86^\circ$ runs, mean 1-ns detrended power RMS in successive 5-ns intervals; all four simulations reached 20 ns.}
\label{fig:fixed}
\end{figure*}
For the coarse small-angle sweep, 1-ns window statistics are taken at 0.1-ns intervals. The large-angle comparison in Fig.~\ref{fig:largeonset}(a) uses 2-ns windows with the same stride; panel (b) retains the instantaneous output intensity relative to the local mean over the same window duration. In the finer reference scan plotted in Fig.~\ref{fig:onset}, the angle decreases from $2.28125^\circ$ to $0.5^\circ$ over 28.5 ns after a 10-ns hold. The front-facet profile is recorded at 0.005-ns intervals; the plotted contrast and coherence loss use 1-ns moving means, and the power variation uses 1-ns detrended windows. For comparison, the coarse small-angle sweep used the bulk transverse variation
\begin{equation}
 C_{\rm bulk}=\frac{\|I(x,z)-\langle I(x,z)\rangle_x\|_2}{\|I(x,z)\|_2}.
\end{equation}
Unlike $C_x$, measured at the output facet, $C_{\rm bulk}$ describes the entire cavity. Its first crossing of 1\% after the initial transient ($t>100$ ns) occurs at $t=324.3$ ns ($\theta=1.3905^\circ$). The coherence proxy and $C_x$ are averaged over the same window. We calculate $C_t$ after least-squares removal of a linear trend. Thus it measures modulation rather than the slow deterministic power drift with angle. This operational criterion is only a way of locating the observed onset and is not an eigenvalue threshold.

Before the small-angle onset the power signal has a weak component near 8.5--9 GHz and its harmonic, close to the axial cavity free spectral range $v_g/(2L)=8.76$ GHz. Low-frequency power modulation grows as the lateral pattern emerges. In the refined large-angle run, a Fourier analysis over 25--31 ns gives a dominant axial power modulation at 5.0 GHz. The phases of the Fourier amplitudes of the two spatially integrated triad intensities differ by approximately $178^\circ$ at this frequency (see Fig.~\ref{fig:filaments}(e)). This is evidence of anticorrelated intensity exchange, not a unique identification of longitudinal optical modes.

\subsection{Transverse and longitudinal refinement}
The coarse transverse grid of the ramps cannot resolve narrow filaments. Separate fixed-angle runs of 15 ns at $3^\circ$ and $5^\circ$ use $N_z=200$ ($\Delta z=25\,\mu$m), $\Delta t=0.5$ ps and the same physical parameters and noise normalization as the ramps. At $3^\circ$, the mean transverse intensity variation over 10--15 ns varies nonmonotonically with the number of transverse points: about 0.95, 12.7, 46.2 and 40.8\% for $N_x=8,16,32,64$. It is close to 1.2\% for $N_x=96,128,160,256$, for both noise seeds 42 and 43 when available. At $5^\circ$ the corresponding high-resolution values are also about 1.2\%. The coherence proxies exceed 99.87\% at $3^\circ$ and 99.96\% at $5^\circ$ for these high-transverse-resolution runs.

The temporal variations are substantially less reproducible: at $3^\circ$, $N_x=256$, the relative detrended power RMS over the final 5 ns is 0.19\% for seed 42 and 38.3\% for seed 43. At $5^\circ$, $N_x=160$, it is 25.9\% and 0.20\%, respectively. We exclude unfinished runs from this comparison. Longitudinal resolution is deliberately low in these checks; neither their temporal fluctuations nor their spatial uniformity establishes full two-dimensional convergence. The finer small-angle geometry tests in Fig.~\ref{fig:fixed} provide a more direct check of the boundary.

For the reference cavity the finer transverse grid shows a persistent ramp crossing of $C_x=5\%$ near 0.925$^\circ$ (Fig.~\ref{fig:onset}) and a slower descending scan gives 0.919$^\circ$. By contrast, the coarse $N_x=8$ ramp crossed a different bulk-variation criterion at 1.39$^\circ$. A state approached from high angle at $1^\circ$ remains nearly smooth for the first 5 ns of the hold, but breaks up over longer times. Thus the delay is not by itself evidence for bistability. The two independent noise starts at $1^\circ$ demonstrate lateral instability. At $1.1^\circ$, $C_x$ is much lower but the coherence proxy is still below unity.
\begin{table*}[!t]
\caption{Geometry test, selected completed fixed-angle holds. Cavity dimensions are $L$ (mm) and $W$ ($\mu$m). The geometric angle is $\arctan(W/2L)$. All statistics use the final 5 ns. An asterisk indicates an independent noise start; otherwise the hold follows a ramp.}
\begin{ruledtabular}
\begin{tabular}{rrrrrrrrr}
$L$ & $W$ & $N_x\times N_z$ & $\theta_g$ (deg)& $\theta$ (deg)& Seed & $C_x$ (\%)& $C_t$ (\%)& $\mathcal C$ (\%)\\\hline
2.5&200&$128\times100$&2.291&1.6&42&1.26&0.014&98.98\\
2.5&200&$128\times100$&2.291&1.6$^*$&42&1.26&0.014&98.98\\
5&100&$64\times200$&0.573&0.8&42&56.73&67.35&51.78\\
5&100&$64\times200$&0.573&0.8$^*$&42&59.10&81.98&53.40\\
10&200&$128\times400$&0.573&0.8&42&72.15&64.07&30.00\\
5&400&$256\times200$&2.291&1.6&42&1.01&0.019&93.96\\
5&200&$128\times200$&1.146&1.0$^*$&42&59.95&55.49&35.55\\
5&200&$128\times200$&1.146&1.0$^*$&43&62.57&58.07&37.57\\
5&200&$128\times200$&1.146&1.0&42&62.89&67.22&36.67\\
5&200&$128\times400$&1.146&1.1$^*$&42&2.43&0.97&85.39\\
\end{tabular}
\end{ruledtabular}
\label{tab:geo}
\end{table*}

The 5\%-contrast ramp crossings for the short, narrow and long cavities in Table~\ref{tab:geo} are $0.919^\circ$, $1.031^\circ$, and $0.938^\circ$, respectively. No crossing was observed in the widest cavity or claimed for the incomplete reverse slow cycle. These are path-dependent dynamic crossings, not stationary thresholds. The two $2.5$-mm cavity holds at $1.6^\circ$ agree to the displayed precision despite different preparations. At $W=400\,\mu$m the low intensity contrast coexists with a lower coherence of 93.96\%, indicating that nearly uniform intensity alone does not ensure a flat phase. The nearly stationary temporal traces in this first-order series contrast with the second-order results below; both the numerical damping and cavity parameters differ, so their individual effects cannot be separated from these comparisons.

In the $86^\circ$ convergence test, the final-window (15--20 ns) temporal RMS values at $N_z=2560$ are 0.277\% and 1.811\% for $\Delta t=0.5$ and 0.25 ps, respectively. For $N_z=10240$, the corresponding values are 0.01965\% and 0.01928\%. The corresponding $C_x$ values are 0.204--0.235\%, and the sampled coherence exceeds 99.999\%. The two finer noise-start calculations agree closely on the late-time decay of the initial oscillation, but a 20-ns window cannot exclude a mode with a much longer growth time. This does not imply decay of oscillations in a ramp-prepared state under the modified transport scheme. This test and the large-angle ramp use different preparations and noise distributions. These observations concern different preparations and numerical schemes from the tests below.

\subsection{Longer fixed-angle tests and optical spectra}
The second-order 30-ns noise-start series uses the full directional diffraction operator with second-order upwind optical transport in both directions. The unfolded-reflection shift operator $S$ gives the spatial symbol $(-3+4S-S^2)/(2\Delta)$ rather than $(S-1)/\Delta$. The prescribed random perturbation is entirely band-limited ($|m_x|\le24$, $|m_z|\le20$, with Gaussian envelopes of widths 9 and 10 in the mode indices); common axial noise realizations are used for matched two- and six-wave simulations. The physical parameters, initial amplitude and continuous noise level are unchanged. Table~\ref{tab:latepower} gives results over the common interval 20--30 ns. The axial power and aperture-mode power are averaged separately, and the ratio of these averages is the power-weighted coherence. $C_t$ is obtained after linear detrending over the indicated analysis window.

\begin{table*}[!t]
\caption{Completed 30-ns noise-start tests, time averages over 20--30 ns. $N_z=400$, $\Delta t=0.5$ ps, $m_r=50$ cm$^{-1}$ for the six-wave cases. $r=m_i/m_r$; a dash denotes an unmodulated two-wave reference. $\overline{F}_{4,w}=\overline{P_4}/\overline{P_f}$ and $\mathcal C_w=\overline{P_f\mathcal C}/\overline{P_f}$. Powers are normalized. $B_0$ is the normalized density per unit aperture width and per mrad, Eq.~\eqref{eq:b0}. Enhancement factors in Fig.~\ref{fig:brightness} use the corresponding seed reference at $N_x=128$. The detrended RMS can exceed 100\% for strongly pulsed output. Horizontal rules separate the principal angle scan, alternative coupling, refined baseline, and independent seed.}
\label{tab:latepower}
\begin{ruledtabular}
\begin{tabular}{rrrrrrrrrrr}
$\theta$ (deg)&$r$&Seed&$N_x$&$\overline{P_f}$&$\overline{P_4}$&$\overline{B_0}$&$\overline{F}_{4,w}$ (\%)&$\mathcal C_w$ (\%)&$C_x$ (\%)&$C_t$ (\%)\\\hline
0&--&42&128&2.018&0.238&0.0290&11.81&5.81&94.64&14.48\\
1&0.677&42&128&0.884&0.439&0.0785&49.62&35.85&67.06&83.77\\
1.1&0.677&42&128&0.912&0.555&0.1084&60.87&48.00&52.16&110.88\\
3&0.677&42&128&0.994&0.899&0.2457&90.44&99.87&1.17&70.42\\
5&0.677&42&128&0.985&0.891&0.2437&90.52&99.96&1.20&68.64\\
11.54&0.677&42&128&0.956&0.866&0.2367&90.51&99.99&1.01&66.34\\
\hline
11.54&0.25&42&128&0.958&0.867&0.2371&90.52&99.996&1.06&64.35\\
\hline
0&--&42&256&2.018&0.239&0.0323&11.85&6.47&94.59&12.98\\
\hline
0&--&43&128&2.019&0.243&0.0333&12.02&6.68&95.22&14.02\\
3&0.677&43&128&0.993&0.898&0.2455&90.44&99.87&1.17&78.60\\
\end{tabular}
\end{ruledtabular}
\end{table*}

In the $3^\circ$ case (seed 42), the gain factors in useful power and on-axis density are 3.40 and 7.37 over 10--30 ns, 3.50 and 7.69 over 15--30 ns, and 3.77 and 8.46 over 20--30 ns. Over 25--30 ns they are 3.74 and 8.51. Refining the unmodulated reference from $N_x=128$ to 256 changes useful power by 0.3\% and on-axis density by 11\%. Another coupling ratio, $r=0.25$ at $11.54^\circ$, gives factors of 3.64 and 8.16. Thus the improvement is robust in these tests, though the precise enhancement is seed-, grid- and window-dependent. At $1.1^\circ$ the second-order run retains substantial angular structure despite the positive long-wave phase diffusion predicted in the bulk; the nearly smooth first-order run is not sufficient to establish complete stabilization there.

\begin{figure*}[!t]
\includegraphics[width=\textwidth]{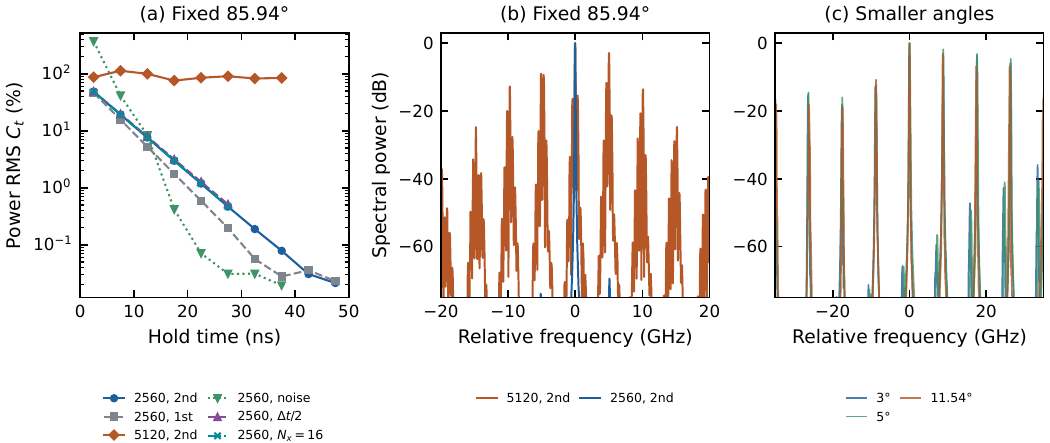}
\caption{Longitudinal dynamics in six-wave calculations. (a) Detrended power RMS in successive 5-ns intervals of fixed-angle holds at $85.94^\circ$. Legend labels indicate $N_z$ and longitudinal upwind order; unlabeled settings are $N_x=8$, $\Delta t=0.25$ ps, second-order longitudinal transport and ramp initialization. (b) Optical spectra of the transverse-mean axial field at the output facet at $85.94^\circ$, for second-order longitudinal transport with $N_z=5120$ (20--40 ns) and 2560 (30--50 ns). (c) Optical spectra over 20--30 ns for the smaller-angle noise-start tests ($128\times400$). The power spectra use Hann windows and are normalized to their own maxima. Relative frequencies are measured modulo the sampling frequency (200 GHz) from the dominant line; the absolute optical detuning is not determined by these sampled data. Characteristic spacings are about 5.05 GHz in (b) and 8.7--8.8 GHz in (c).}
\label{fig:longmodes}
\end{figure*}

The large-angle hold starts from the $26$-ns field of the refined angle ramp at $85.94^\circ=80^\circ+(9.9^\circ/35)\,21$ (written as $86^\circ$ for the nearby fixed-angle noise-start and eigenmode tests). Six completed tests use first- or second-order longitudinal transport, first-order transverse transport, and either the ramp initial condition or noise. The band-limited perturbation uses $|m_x|\le3$, $|m_z|\le20$, with Gaussian widths 2 and 10. At $N_z=2560$ and $\Delta t=0.25$ ps, the power RMS in 20--30 ns is 0.90\% for the second-order scheme, 0.44\% for first order, and 0.055\% for the second-order noise start. Halving $\Delta t$ gives 0.97\%; doubling $N_x$ gives 0.90\%. In the $N_z=5120$ second-order run, the RMS is 88.15\% and remains 84.6\% in 35--40 ns. For all six runs the mean axial power is 0.863--0.866, the transverse intensity contrast 0.23--0.25\% and the sampled power-weighted coherence exceeds 99.9997\%. In the $N_z=2560$ second-order ramp continuation, a least-squares fit to the logarithm of the 5-ns power RMS values for 5--35 ns yields an amplitude damping rate of approximately $-0.185$ ns$^{-1}$. This is an empirical decay rate of a time-dependent trajectory, distinct from the $-0.835$ ns$^{-1}$ targeted finite-cavity eigenvalue in Table~\ref{tab:eigmodes} and the $-0.0103$ ns$^{-1}$ first-order periodic-symbol exponent of Sec.~S1. The integrated triad intensities at $N_z=5120$ are strongly anticorrelated (correlation $-0.989$ over 20--40 ns). The spectrum therefore supports a longitudinal modulation mechanism; results do not establish convergence of its nonlinear amplitude or prove bistability.

In these optical-envelope equations the rapid standing-wave fringes are not explicitly sampled. At $\lambda_0=808$ nm and $n=3.424$ the carrier wavelength in the material is 236 nm and the counterpropagating intensity-beat period is 118 nm, giving about $4.24\times10^4$ such periods within the 5-mm cavity. The envelope grid resolves variations relative to the chosen carriers, not these fringes. Adjacent longitudinal cavity modes differ in longitudinal wave number by approximately $\pi/L$ in a simple Fabry--P\'erot cavity. Much finer grids can nonetheless be required to resolve the dispersion, damping, and interference of envelope sidebands reliably. For example, the near-square four-envelope representation below must resolve the beat between two oblique carrier components within the same envelope. The six independent-wave equations omit this microscopic interference in their carrier saturation. 

\section{Four envelopes and selected finite-cavity eigenmodes}

At $\theta=90^\circ$ the two oblique waves from the forward and backward triads coincide in each transverse direction. Close to this limit, let $q=k_0\cos\theta$. A four-envelope representation uses two axial fields $A_s$ ($s=\pm1$) and two lateral fields $B_r$ ($r=\pm1$). The latter carry two resonant spectral components at $K_z=\pm q$. The coupling from $A_s$ to $B_r$ is $c\exp[\ii s q(z-L/2)]$, and the reverse coupling is $c\exp[-\ii s q(z-L/2)]$. At $q=0$ this becomes the four-wave square graph. A paraxial carrier shift $-q^2/(2k_0)$ in the transverse propagation direction compensates the longitudinal diffraction detuning at $K_z=\pm q$. Unlike the independent six-wave envelopes, the four-envelope carrier equation includes interference between the two longitudinal components within each $B_r$.

We perform a reverse sweep from $90^\circ$ to $86^\circ$ over 35 ns following a 5-ns noise-start hold, on a grid $8\times8192$ with $\Delta t=0.25$ ps. The same physical carrier parameters and coupling ratio are used. The four-envelope calculation incorporates spectral longitudinal diffraction of the lateral envelopes with Neumann boundaries (idealized unit reflection) and an angle-dependent uniform gain compensation based on the larger of the continuous and discrete homogeneous optical growth maxima. Thus it is not precisely the same boundary-value problem as the six-wave calculation. At $86^\circ$ the beat period $\pi/q\simeq1.69\,\mu$m is covered by only 2.77 grid points; higher harmonics need finer resolution.

The two lateral resonances appear at the expected relative angles $\pm(90^\circ-\theta)$ in the computed envelope spectra. The four-envelope trajectory shows large temporal modulation near the beginning of the ramp, decreasing as the angle departs from $90^\circ$. As shown in Fig.~\ref{fig:largeonset}(a), near $87^\circ$ its temporal RMS is about 0.83\%, compared with about 73\% in the refined six-wave trajectory. The mean transverse RMS remains small (0.25\% versus 0.24\%), and both have coherence exceeding 99.99\% on the eight sampled transverse points. There is also a frequency component near 4.5--4.8 GHz in the four-envelope output; a much faster, weak modulation near 42 GHz persists at the end of the ramp. The origin of the latter is not established.

The two high-angle representations agree qualitatively that temporal modulation need not destroy transverse coherence. Table~\ref{tab:rampcompare} identifies the differences that prevent a controlled comparison of their temporal amplitudes or coherent powers. A matched fixed-angle calculation is the next test of the relation between the two models.
\begin{table*}[!t]
\caption{Comparison of the two completed high-angle sweeps. Both have a 5-ns noise-start hold, a 35-ns ramp, $m_r=50$ cm$^{-1}$, $m_i/m_r=0.677$, $p=12$, and $\Delta t=0.25$ ps. Grid-dependent noise realizations and different evolution paths remain.}
\label{tab:rampcompare}
\begin{ruledtabular}
\begin{tabular}{p{.24\textwidth}p{.335\textwidth}p{.34\textwidth}}
 & Six independent waves & Four envelopes \\ \hline
Angle path & $80^\circ\rightarrow89.9^\circ$ & $90^\circ\rightarrow86^\circ$ \\
Ramp rate (deg/ns) & $+9.9/35$ & $-4/35$ \\
Grid & $8\times10240$ & $8\times8192$ \\
Tilted-wave propagation & Specular end reflection; centered diffraction & Neumann axial boundary; spectral diffraction \\
Gain compensation & $\sqrt{2}m_r$ & Angle-dependent reference-band maximum \\
Carrier saturation & Sum of six directional intensities & Includes lateral-envelope beat interference \\
Beat resolution at $86^\circ$ & Separate carrier envelopes & 2.77 grid points per beat period \\
\end{tabular}
\end{ruledtabular}
\end{table*}

\subsection{Spatially resolved stationary states}
Using the parameters of Table~\ref{tab:cavity}, we solve the nonlinear stationary rotating-frame equations
\begin{align}
 0&=[\mathcal L_0+(1-\ii h)N_s-\ii\Omega]\bm a,\\
 0&=(p-N_s(1+\textstyle\sum_j|a_j|^2))/\tau_N+D_N\nabla^2N_s.
\end{align}
The spatial operator $\mathcal L_0$ includes the semidiscrete optical coupling, loss, upwind transport with boundary reflections, and centered directional diffraction. A global phase gauge removes the phase degeneracy. Linearization uses real and imaginary quadratures plus the carrier perturbation, and eigenvalues are computed near selected complex shifts. This is the Jacobian of the semidiscrete generator, not of the finite-step split integrator. A directional finite-difference check gave relative Jacobian error $1.7\times10^{-10}$.

At $86^\circ$ we continued a stationary field from a coarse grid using the refined 20-ns simulation as the initial seed. The targeted 4.9-GHz intensity mode is almost independent of transverse position; the adjacent-grid complex longitudinal intensity profile overlaps exceed 0.9999. The decay rate of this selected mode still varies with resolution (Table~\ref{tab:eigmodes}):
\begin{table}[!b]
\caption{Selected near-4.9-GHz six-wave cavity mode at $86^\circ$, $N_x=8$. Negative growth describes this particular mode, not the entire spectrum.}
\label{tab:eigmodes}
\begin{ruledtabular}
\begin{tabular}{rrr}
$N_z$& Frequency (GHz)&Growth (ns$^{-1}$)\\\hline
160&4.892&$-0.299$\\
320&4.891&$-0.187$\\
640&4.884&$-0.186$\\
1280&4.867&$-0.342$\\
2560&4.871&$-0.835$\\
\end{tabular}
\end{ruledtabular}
\end{table}
A different selected mode at $N_z=2560$ has frequency 4.713 GHz and growth $-0.260$ ns$^{-1}$. The exact-square four-wave calculation at $8\times160$ yields a targeted relaxation-like pair at 1.308 GHz with growth $-0.370$ ns$^{-1}$. Off-square four-envelope finite-cavity eigenmodes have not been computed; the longitudinal carrier beats would need to be resolved. Coarse-grid small-angle stationary fields were also obtained, but their transverse spectra cannot locate the threshold. Neither these targeted eigenvalues nor the periodic homogeneous spectrum alone resolve the longitudinal cavity stability question.

\subsection{Choice of parameters}
The ratio $m_i/m_r=0.677$ follows from the homogeneous phase-diffusion optimum at fixed $m_r$. In the idealized cavity, targeted threshold candidates on $8\times160$ at $86^\circ$ move from $p_{\rm th}=14.79$ to 2.58 when $R_x$ increases from 0.3 to 0.99; at $1^\circ$ they change from 2.88 to 2.73. A simple estimate follows by treating the discrete directional losses as round-trip averages. For field amplitudes the axial loss is $\alpha_a=-\ln(R_1R_2)/(4L)$ and the tilted-wave loss is $\alpha_o=\alpha_a\cos\theta-\sin\theta\ln R_x/(2W)$. The unsaturated threshold of one symmetric triad is then approximately
\begin{equation}
 p_{\rm th}\simeq\gamma+\sqrt{2}m_r-
 \max\operatorname{Re}\mathrm{eig}\big[cJ_3-\operatorname{diag}(\alpha_a,\alpha_o,\alpha_o)\big].
\label{eq:pth_est}
\end{equation}
At $86^\circ$ this gives 16.4, 3.09 and 2.58 cm$^{-1}$ for $R_x=0.3,0.95,0.99$; at $1^\circ$, 2.99, 2.74 and 2.73 cm$^{-1}$. These estimates neglect spatial variation and the reflection phases, but explain the strong angular dependence of the side loss. At a planar semiconductor--air end facet the tilted central rays would emerge at $\arcsin(n\sin\theta)$, or approximately $10.3^\circ$, $17.4^\circ$, and $43.2^\circ$ for internal angles $3^\circ$, $5^\circ$, and $11.54^\circ$. Above the critical angle $\arcsin(1/n)\simeq16.98^\circ$ they cannot directly escape that planar end facet as propagating rays; they may still be redirected or lost elsewhere. Treating $R_x$ and the end reflectivities as angle independent therefore represents idealized coatings or effective boundary losses. These preliminary estimates motivate comparisons at both fixed pump and fixed relative pump $p/p_{\rm th}$. Optimizing coherent output requires variation of $R_x$, $m_r$, $m_i/m_r$ and the angle and phase dependence of reflection.

\section{Carrier diffusion and material implementation}
\subsection{Material modulation}
The period of the grating decreases as we increase the diffraction angle. Can such a short-period gain modulation be produced by modulating the current? For a weak pump modulation with spatial harmonic $p_{\bm Q}$, the stationary inversion modulation is
\begin{equation}
 N_{\bm Q}=\frac{p_{\bm Q}}{1+L_D^2|\bm Q|^2}.
\end{equation}
For a fixed optical intensity $I_0$, the denominator is $1+I_0+L_D^2|\bm Q|^2$. With $D_N=26$ cm$^2$/s and $\tau_N=2.2$ ns, we obtain $L_D=2.39\,\mu$m. The orthogonal grating has period $\Lambda=236$ nm, so that its pump harmonics are suppressed by the factor $F_D=[1+2(2\pi L_D/\Lambda)^2]^{-1}\simeq1.23\times10^{-4}$. For comparison, the paraxial grating (periods 4 and 135.6 $\mu$m) gives $F_D\simeq0.066$. A current modulation alone would hardly produce the desired orthogonal gain grating. At $1.5^\circ$, $d_x=9.01\,\mu$m, $d_z=689\,\mu$m, and $F_D=0.265$; at $3^\circ$, $F_D=0.0825$. The weaker-coupling tests of Sec.~\ref{sec:directpilot} are thus relevant to wider-period structures. These are unsaturated attenuation factors, not measurements of the grating under lasing conditions.

Alternatively, we can modulate the material itself. A periodic band edge or optical confinement factor gives a gain $g(\bm r,N)=\Gamma(\bm r)g_{\rm mat}[N,E_g(\bm r)]-a(\bm r)$, even for a uniform inversion. Gain/loss-coupled DFB lasers with patterned quantum wells or superlattices have been fabricated \cite{tsang92}. Quantum-well intermixing can also change the band edge locally \cite{skogen03,bryce96}. These techniques suggest possible routes to a two-dimensional grating, although the attainable gain modulation at 236 nm is not yet known. For example, Ref.~\cite{bryce96} reported a 1.25-$\mu$m intermixing grating.
Another possibility is a periodic absorbing layer. A passive loss profile $a(\bm r)=a_0-4m_r\cos(q_x x)\cos(q_z z)$ must have $a_0\geq4m_r$. In the six-wave equations we subtract only $\sqrt{2}m_r$; an actual passive absorber would therefore require at least $(4-\sqrt{2})m_r$ additional uniform field gain relative to this normalization, about 129 cm$^{-1}$ at $m_r=50$ cm$^{-1}$. Its absorption saturation and heating would also need to be considered. Carrier localization in quantum dots may help to retain a short-period pump grating, but for the orthogonal geometry a diffusion length below 26.6 nm is needed to preserve half the unsaturated modulation.
Even if the material grating is fixed, diffusion still redistributes the carrier depletion caused by the field. We retain diffusion both in the initial comparison of filament formation (Fig.~\ref{fig:filaments}) and in the completed angle ramps. The physical-parameter stationary-state analysis above also retains diffusion.

\textit{Isolated active cells.} Let $S_j$ be the area of cell $j$ and $\bm r_j$ its center. Rapid intracell diffusion without intercell diffusion gives an overlap matrix $T_{ab}=|S_j|^{-1}\int_{S_j}e^{\ii(\bm k_b-\bm k_a)\cdot(\bm r-\bm r_j)}d^2r$ (a sinc product for rectangular cells). The gain becomes $(1-\ii h)N_j T$ and the inversion saturation is $N_j(1+\bm A_j^\dagger T\bm A_j)$. This proposed carrier-isolation model remains to be tested.

\section{Weak gratings and the direct two-envelope comparison}
\label{sec:directpilot}

\begin{table*}[!t]
\caption{Weak-grating comparison of the direct two-envelope and independent six-wave models, $\theta=1.5^\circ$, $m_r=2$ cm$^{-1}$, $r=0.677$, commensurate cavity with $R_x=1$. All runs reach approximately 10 ns; averages use the common 5--10 ns interval. $P_{4,\mathrm{full}}$ is the forward reconstructed field power within $\pm4$ mrad, including interference between its diffraction orders. $\mathcal C_w$, $C_x$, and $C_t$ describe only the central component. $N_q$ is the projection onto $\cos(q_x x)\cos(q_z z)$.}
\label{tab:direct}
\begin{ruledtabular}
\begin{tabular}{lrrrrrrr}
Model&$N_x\times N_z$&$\Delta t$ (ps)&$\overline{P}_{4,\mathrm{full}}$&$\mathcal C_w$ (\%)&$C_x$ (\%)&$C_t$ (\%)&$\overline N_q$ (cm$^{-1}$)\\\hline
6 waves&$128\times80$&1&0.940&99.999997&0.030&87.14&$\simeq0$\\
6 waves&$128\times112$&0.492&0.929&99.999903&0.080&90.03&$\simeq0$\\
2 envelopes&$256\times112$&0.492&0.767&99.999984&0.051&71.54&$-0.550$\\
2 envelopes&$384\times112$&0.492&0.767&99.999984&0.051&71.53&$-0.550$\\
\end{tabular}
\end{ruledtabular}
\end{table*}

\begin{figure*}[!t]
\includegraphics[width=.90\textwidth]{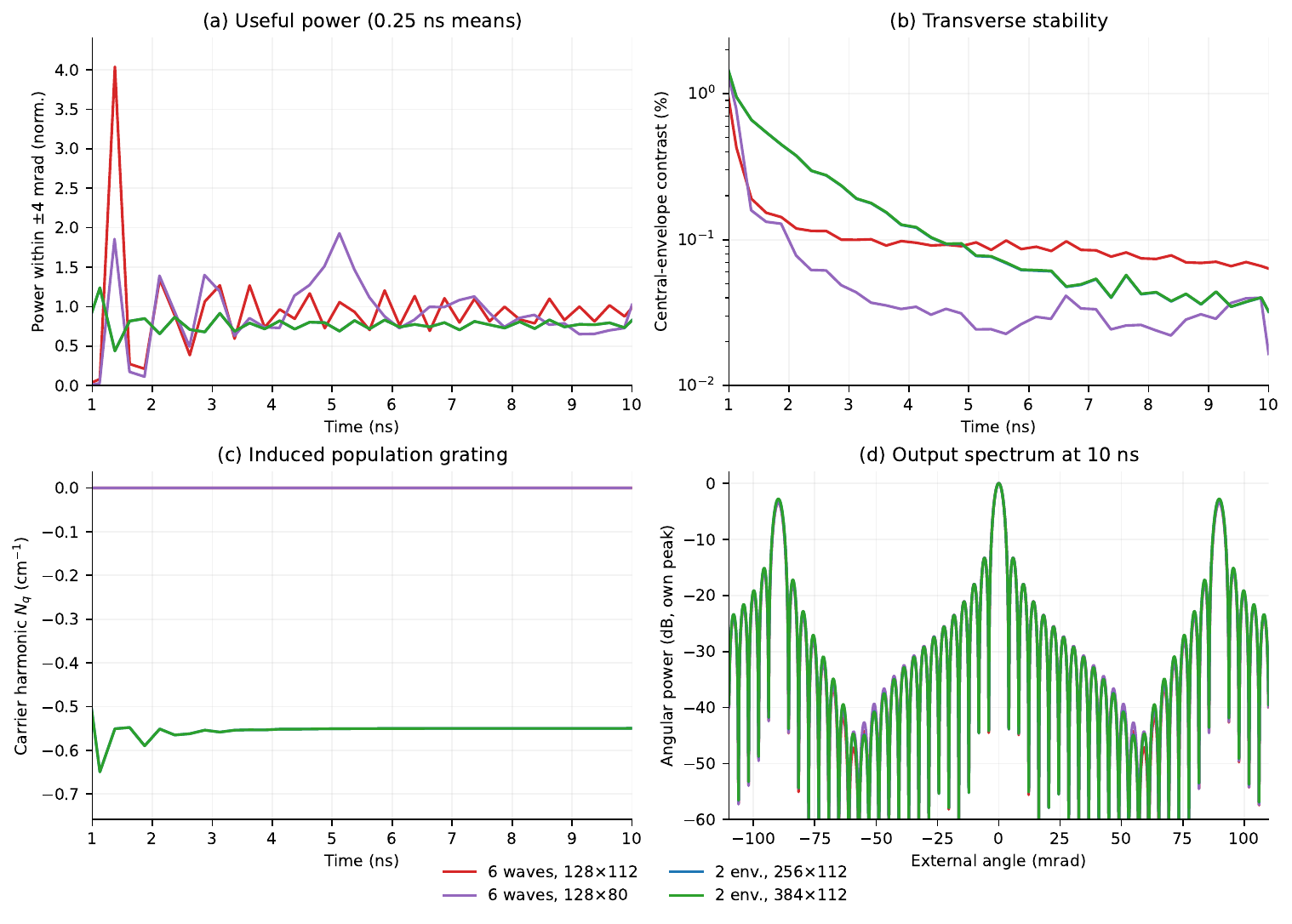}
\caption{Direct paraxial benchmark of Table~\ref{tab:direct}. (a) Forward reconstructed power within $\pm4$ mrad (0.25-ns averages); (b) central-component transverse intensity contrast (0.25-ns averages); (c) projection of carrier inversion on the grating harmonic; (d) normalized full forward angular power density at the final snapshot. The tilted orders at about $\pm90$ mrad are separated from the near-axial main lobe. The spectra illustrate spatial coherence at that instant, not longitudinal spectral purity.}
\label{fig:direct}
\end{figure*}

\subsection{Weak optical coupling at small angles}
The long-wave criterion in Eq.~\eqref{eq:minangle} does not give a lower bound on $m_r$ at fixed $\theta$ because weaker coupling increases the magnitude of the local curvature but reduces its momentum range. We scan the full homogeneous six-wave stability matrix over $0.05\leq |K_x|\leq12000$ cm$^{-1}$ at $K_z=0$. At $1.5^\circ$, $r=0.677$, the first sampled stable branch occurs near $m_r=0.98$ cm$^{-1}$; finite-wave-number instability survives for some weaker gratings even above the long-wave angular threshold. This is a bulk estimate.

A set of 10-ns six-wave noise-start tests at weak coupling uses the reference cavity and $128\times80$, $\Delta t=1$ ps, second-order transport, and seed 42. The imposed grating at $\theta=1.5^\circ$, $m_r=2$ cm$^{-1}$, $r=0.677$ yields $C_x=0.49\%$ and $\mathcal C_w=99.995\%$ over 5--10 ns, with the useful axial power and on-axis density enhanced by factors 3.00 and 7.47 relative to the unmodulated run on this grid. At $3^\circ$ and $m_r=1$ cm$^{-1}$ the lateral contrast grows to 26.4\% over 8--10 ns. With $m_r=2$ cm$^{-1}$ at $3^\circ$, both $r=0$ and $r=-2.5$ also produce nearly uniform outputs in the pilot. For the latter, bulk positive growth occurs below approximately $153$ cm$^{-1}$, whereas $\pi/W=157$ cm$^{-1}$ for the 200-$\mu$m cavity, suggesting that finite width may suppress the longest unstable wavelengths. This simple momentum comparison is not a finite-cavity eigenanalysis. All these weak-coupling results are limited in time and longitudinal resolution.

\subsection{Direct paraxial envelopes including carrier interference}
At small angle, an independent representation is available without truncating each propagation direction to a resonant triad. We use two counterpropagating paraxial fields $E_\pm$ in length-scaled time:
\begin{align}
\partial_s E_\pm={}&\mp\partial_z E_\pm+
\frac{\ii}{2k_0}\partial_x^2 E_\pm\nonumber\\
&+\big[(1-\ii h)N-\gamma-\sqrt2 m_r\\
&\quad+4c\cos(q_x x)\cos(q_z z)\big]E_\pm .\nonumber
\end{align}
The carrier equation is Eq.~\eqref{eq:carrier} with $I=|E_+|^2+|E_-|^2$. Thus interference of the axial and oblique components within each paraxial envelope drives carrier depletion directly. Interference of the counterpropagating optical carriers at the optical standing-wave period is still averaged out. The imposed modulation is optical rather than an explicitly modeled electrode current.

For $\theta=1.5^\circ$, $m_r=2$ cm$^{-1}$ and $r=0.677$, we choose $W=22d_x=198.33\,\mu$m and $L=7d_z=4.8205$ mm so the grating phases are commensurate with the reflecting boundaries. Both representations use lossless lateral reflection ($R_x=1$), $R_1=1$, $R_2=0.3$, the same material parameters and reference gain compensation, and corresponding band-limited noise with seed 42. The direct calculation uses Neumann spectral diffraction and exact axial characteristic transport with reflection. Carrier diffusion is spectral with zero normal flux. The six-wave comparison uses spectral unfolded longitudinal transport, second-order transverse transport, and its own directional diffraction discretization. The paraxial longitudinal detuning $q_z-q_x^2/(2k_0)=0.0156$ cm$^{-1}$ is small compared with $m_r$. A homogeneous paraxial Floquet expansion including nonresonant harmonics gives the near-axis coupling eigenvalue $2.85038+\ii1.91472$ cm$^{-1}$ at $K_x=K_z=0$, compared with $2.82843+\ii1.91485$ cm$^{-1}$ for the resonant triad (before uniform gain compensation).

In the direct case we extract the central component by cosine-spectral filtering at $|K_x|<q_x/2$; the rapid interference fringes of the full coherent field are not interpreted as filamentation of that component. Table~\ref{tab:direct} shows almost identical results for the two direct transverse grids. All four calculations have nearly perfect central-component coherence despite strong temporal modulation. On the common longitudinal grid the direct model gives about 17.5\% less useful power than the six-wave model. It also develops a carrier harmonic $\overline N_q\simeq-0.55$ cm$^{-1}$, where $N_q=\langle N\cos(q_x x)\cos(q_z z)\rangle_{x,z}$. Its contribution at the projected cosine-product coupling harmonic is $(1-\ii h)\overline N_q\simeq-0.55+\ii1.375$ cm$^{-1}$, which can change the effective grating substantially for such weak imposed coupling. It is not necessarily the sole cause of the power difference: the propagation and reflection discretizations are not identical, other carrier harmonics are present, and neither time nor longitudinal convergence has been established. This benchmark supports the qualitative transverse prediction but does not validate quantitative output powers across models at arbitrary angles.

\subsection{Implications for patterned current}
At $1.5^\circ$ the unsaturated pump Fourier coefficient needed for a prescribed gain harmonic $m_r=2$ cm$^{-1}$ would be $m_r/F_D\simeq7.56$ cm$^{-1}$, if the only mechanism were carrier modulation. For a sinusoidal pump $p(\bm r)=p_0+4p_q\cos(q_x x)\cos(q_z z)$ with $p_0=12$ cm$^{-1}$, nonnegative pump requires $|p_q|\leq3$ cm$^{-1}$. Carrier depletion further changes the response. In addition, the carrier-induced index modulation fixes the ratio $r=-h$, unlike the independently prescribed optical coupling. The micron-scale period therefore improves the prospect of a patterned electrode but does not by itself establish that current modulation alone produces the desired grating. A calculation with the patterned pump and self-consistent carrier response, possibly combined with an independently patterned index, is required.

\FloatBarrier

\end{document}